\pdfoutput=1
\documentclass[11pt]{article}

\usepackage[utf8]{inputenc}
\usepackage{amsmath}
\usepackage{amsthm}
\usepackage{loopgt}

\usepackage{hyperref}
\usepackage{url}
\usepackage{booktabs}
\usepackage{nicefrac}
\usepackage{microtype}
\usepackage{graphicx}
\usepackage[authoryear,round]{natbib}
\usepackage{doi}

\usepackage{subcaption}
\usepackage{rotating}
\usepackage{enumitem}
\usepackage{diagbox}
\usepackage{makecell}

\usepackage{cleveref}

\headerlogo{\includegraphics[height=15pt]{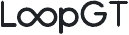}}
\siteurl{https://loopgt.zhaochi.net}
\settitlewidth{0.69\textwidth}

\author{%
  {\authorfont Chi~Zhao\,\href{https://orcid.org/0000-0002-1166-7578}%
    {\raisebox{-0.12ex}{\includegraphics[height=1.55ex]{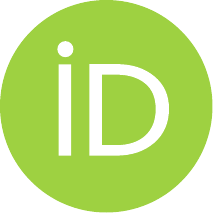}}}}\\
  {\affilfont Saint Petersburg State University, 7/9 Universitetskaya nab.,
    Saint Petersburg, 199034, Russia}\\
  {\affilfont\href{mailto:chi.zhao@spbu.ru}{chi.zhao@spbu.ru}}%
}

\hypersetup{
  pdfauthor={Chi Zhao},
}

\usepackage{xcolor}
\usepackage{array}
\usepackage{tabularx}
\usepackage{tikz}
\usetikzlibrary{arrows.meta,calc,positioning}
\usepackage{tcolorbox}

\newtcolorbox{codeblock}{colback=black!4, colframe=black!22, boxrule=0.5pt,
  arc=2.5pt, left=8pt, right=8pt, top=5pt, bottom=5pt,
  fontupper=\small\ttfamily\frenchspacing, before upper=\raggedright}

\tcbuselibrary{listings,breakable}
\newtcblisting{promptbox}{listing only, breakable, colback=black!4,
  colframe=black!22, boxrule=0.5pt, arc=2.5pt, left=8pt, right=8pt, top=5pt,
  bottom=5pt, listing options={basicstyle=\footnotesize\ttfamily,
  columns=fullflexible, keepspaces=true, breaklines=true}}

\DisableLigatures[-]{encoding = *, family = tt*}

\hypersetup{pdftitle={LoopGT: A Discovery Loop for Game Theory Research}}

\crefname{section}{Section}{Sections}
\Crefname{section}{Section}{Sections}
\crefname{subsection}{Section}{Sections}
\Crefname{subsection}{Section}{Sections}
\crefname{appendix}{Appendix}{Appendices}
\Crefname{appendix}{Appendix}{Appendices}
\crefname{figure}{Figure}{Figures}
\Crefname{figure}{Figure}{Figures}
\crefname{table}{Table}{Tables}
\Crefname{table}{Table}{Tables}
\crefname{theorem}{Theorem}{Theorems}
\Crefname{theorem}{Theorem}{Theorems}

\definecolor{agentc}{RGB}{0,114,178}
\definecolor{machinec}{RGB}{0,158,115}
\definecolor{peoplec}{RGB}{213,94,0}
\definecolor{stepc}{RGB}{90,90,90}

\newtheorem{theorem}{Theorem}

\newcommand{\code}[1]{\texttt{\detokenize{#1}}}
\newcommand{\Sum}{\mathrm{Sum}}
\newcommand{\repo}{\url{https://github.com/vectorsss/LoopGT}}
\newcommand{\snapshot}{9f8feab0a62080c0e7f5f1e1d4a7f5d09ceaac09}
\newcommand{\leanproof}[2]{%
  \href{https://github.com/vectorsss/LoopGT/blob/\snapshot/lean/LoopGT/Domains/#1.lean\#L#2}{Lean proof}}
\renewcommand{\shorttitle}{LoopGT: A Discovery Loop for Game Theory Research}

\begin{document}

\title{LoopGT: A Discovery Loop for Game Theory Research%
\thanks{The code, formal statements, proofs and run records are at \repo.
The project site at \url{https://loopgt.zhaochi.net} tracks the results and
open questions.}}
\date{December 2026}
\maketitle

\begin{abstract}
We present LoopGT, an open-source framework for automated research in game
theory. Many questions in game theory share a common mathematical model,
and progress on one question often suggests others. LoopGT is designed to
make this process cumulative. Starting from a paper or a stated question,
language-model agents formalise the model in Lean, reproduce known results
and survey the literature for open problems. Selected questions become
formal challenges whose definitions are tested against examples and
published results before proof search begins. Researchers and agents can
improve bounds or settle conjectures on these challenges. Agents can
also propose new claims for independent review.
Lean checks the proofs, and subsequent rounds of research build on the
results and models already established. As of December 2026, LoopGT has
produced 26 results with Lean proofs across five areas of game theory.
For symmetric $k$-uniform congestion games with affine costs, our upper
bound on the pure price of anarchy matches the known asymptotic lower
bound of $1.35188\ldots$ and holds for every number of players. For three
agents with additive valuations over indivisible goods, the maximin-share
guarantee improves from $11/12$ to $24/25$. Our long-term goal is to
build an open collection of formal models, theorems and research questions
that researchers and agents can continue to extend.
\end{abstract}

\keywords{automated research \and game theory \and language-model agents
\and multi-agent orchestration \and \mbox{formal verification} \and Lean~4}

\section{Introduction}
\label{sec:intro}

Suppose we know that every game in a family has a pure Nash equilibrium.
How high can the social cost of an equilibrium be relative to the optimum?
An upper bound invites a search for a game that attains it. Such a game
may reveal what causes the loss of efficiency and suggest conditions
under which the bound improves. This sequence illustrates why game theory
lends itself to automated research. Many questions share a model, and
progress often takes a form that a machine can check, such as a tighter
bound, a weaker hypothesis or a counterexample.

Can an automated system start from a paper, identify questions that
remain open, make progress on them and use the answers to guide further
research? To compare successive bounds it must keep the assumptions
fixed. To pursue a new question it must determine which parts of an
earlier argument still apply.

We built LoopGT, an open-source framework for game theory research, to
explore this question. Given a paper, language-model agents formalise its
model in Lean, reproduce selected theorems and survey the literature for
open questions. Researchers can also supply a question directly. LoopGT
keeps a public record of the model, questions, proofs and sources. Each
new survey builds on earlier results and can suggest further questions
on the same model.

Agents turn selected questions into formal \emph{challenges}. For a
bound, they specify the family of games, the quantity of interest and
the published bounds to improve. They test the definitions by proving
facts about examples and known special cases, a step we call
\emph{calibration}. Once the challenge is sealed, researchers and agents
can choose different bounds to prove. Lean checks each proof against
the same specification. Agents can also propose claims for independent
review.

In budget aggregation with Euclidean preferences, can a mechanism be
strategy-proof, unanimous and proportional for all numbers of voters
$n\geq2$ and projects $m\geq3$? A solver ruled this out for two voters
and three projects. We asked whether it was impossible at \emph{every}
size. Another solver constructed a mechanism for two voters and four
projects. We then asked how far the two results extended. A solver proved
existence for four projects and any number of voters, and reused the
two-voter proof to establish impossibility for three projects and every
even number of voters (\cref{sec:budget}).

Starting from four papers and one stated question, LoopGT has recorded
26 results with Lean proofs across five areas of game theory. These
include 20 solutions to 15 distinct challenges and six claims reviewed
separately by agents. For symmetric $k$-uniform congestion games with
nonnegative affine costs, we show that the asymptotically sharp upper bound
on the pure price of anarchy holds for every number of players.
For three agents with additive valuations over indivisible goods, the
interval for the optimal maximin-share guarantee narrows from
$[11/12,39/40]$ to $[24/25,39/40]$. We also report results on budget
aggregation, pollution control and repeated potential games.

\paragraph{Related work.}
LoopGT builds on Lean~4 and mathlib \citep{lean4,mathlib}. Language
models can formalise statements \citep{autoformalization}, sketch proofs
\citep{dsp} and generate tactics \citep{leandojo}. Like LoopGT, Theo
tests new definitions with auxiliary lemmas \citep{theo}. EconCSLib
collects reusable definitions and theorems in computational economics
\citep{econcs}, and Formal Conjectures maintains a collection of formal
research problems \citep{formalconjectures}.

The choice of task shapes how an automated system evaluates an idea.
FunSearch and AlphaEvolve use problem-specific evaluators to guide
program search \citep{funsearch,alphaevolve}. The AI Scientist runs
machine-learning experiments \citep{aiscientist}, while Co-Scientist
compares and ranks biomedical hypotheses \citep{coscientist}. For some
open computational problems, LAIF supplies Lean proofs \citep{laif}.

Cogentic retains lemmas across rounds of proof search and adversarial
verification \citep{cogentic}.
LongTails fixes an optimisation problem in Lean and lets agents improve
the oracle-complexity bound \citep{longtails}. In LoopGT, agents use the
same model to reproduce known theorems and pose new challenges. A solution
to one challenge can supply a lemma for another.

\Cref{sec:framework} describes LoopGT, \cref{sec:results} presents our
results and \cref{sec:discussion} outlines future work.
Appendices~\ref{app:results}, \ref{app:runs} and~\ref{app:statement}
give all 26 results, run statistics and the original maximin-share question.

\section{The framework}
\label{sec:framework}

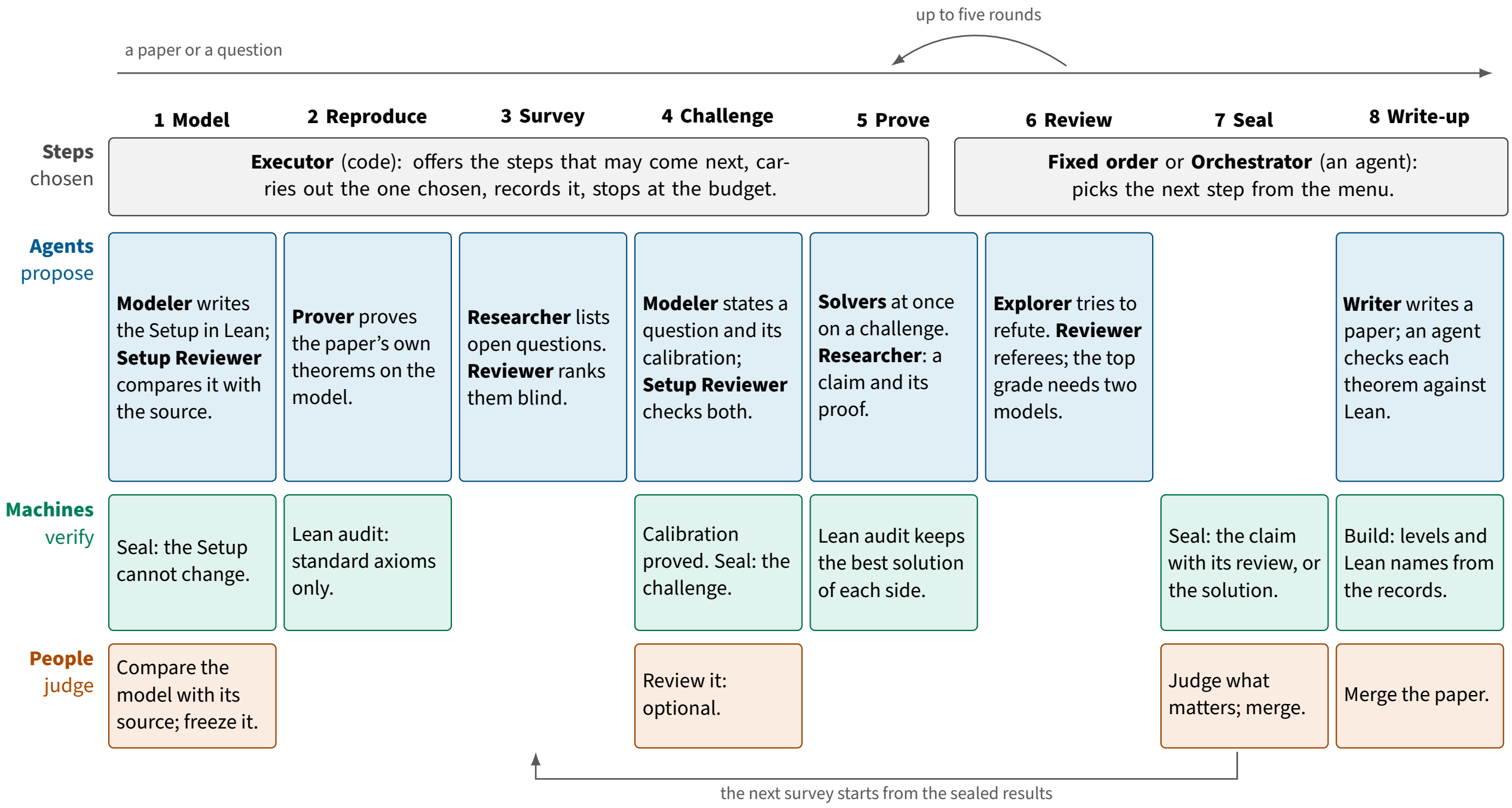
\begin{figure}[t]
\centering
\makebox[\linewidth][c]{%
\begin{tikzpicture}[x=1cm,y=1cm,
  every node/.style={font=\sffamily\scriptsize},
  cell/.style={draw=#1!70!black, fill=#1!12, line width=0.4pt,
    rounded corners=1.5pt, align=flush left, text width=1.68cm,
    inner sep=2.4pt, anchor=north west},
  wide/.style={draw=stepc!70!black, fill=stepc!8, line width=0.4pt,
    rounded corners=1.5pt, align=center, inner sep=2.4pt, anchor=north west},
  head/.style={align=center, text width=1.84cm, inner sep=0pt,
    anchor=south west, font=\sffamily\scriptsize\bfseries},
  lane/.style={align=right, text width=1.05cm, inner sep=2pt,
    anchor=north east, font=\sffamily\scriptsize\bfseries, text=#1!80!black},
  flow/.style={-{Latex[length=1.5mm]}, line width=0.5pt, black!65},
  note/.style={font=\sffamily\tiny, text=black!65, align=center}]
\def\cw{1.94}
\foreach \i/\name in {0/1\ Model, 1/2\ Reproduce, 2/3\ Survey,
    3/4\ Challenge, 4/5\ Prove, 5/6\ Review, 6/7\ Seal, 7/8\ Write-up}
  \node[head] at (\i*\cw, 0.06) {\name};
\draw[flow] (0.1, 0.66) -- (8*\cw-0.2, 0.66);
\node[note, anchor=south west] at (0.05, 0.68) {a paper or a question};
\draw[flow] (5*\cw+0.9, 0.74) to[bend right=35]
  node[note, above] {up to five rounds} (4*\cw+0.9, 0.74);
\node[lane=stepc] at (-0.08, -0.05) {Steps\\\mdseries chosen};
\node[wide, text width=8.9cm, minimum height=0.86cm] at (0, -0.05)
  {\textbf{Executor} (code): offers the steps that may come next, carries
   out the one chosen, records it, stops at the budget.};
\node[wide, text width=5.95cm, minimum height=0.86cm] at (4.85*\cw-0.05, -0.05)
  {\textbf{Fixed order} or \textbf{Orchestrator} (an agent): picks the next
   step from the menu.};
\node[lane=agentc] at (-0.08, -1.1) {Agents\\\mdseries propose};
\foreach \i/\txt in {
  0/{\textbf{Modeler} writes the Setup in Lean; \textbf{Setup Reviewer}
     compares it with the source.},
  1/{\textbf{Prover} proves the paper's own theorems on the model.},
  2/{\textbf{Researcher} lists open questions. \textbf{Reviewer} ranks them
     blind.},
  3/{\textbf{Modeler} states a question and its calibration;
     \textbf{Setup Reviewer} checks both.},
  4/{\textbf{Solvers} at once on a challenge. \textbf{Researcher}: a claim and
     its proof.},
  5/{\textbf{Explorer} tries to refute. \textbf{Reviewer} referees; the top
     grade needs two models.},
  7/{\textbf{Writer} writes a paper; an agent checks each theorem against
     Lean.}}
  \node[cell=agentc, minimum height=2.75cm] at (\i*\cw, -1.1) {\txt};
\node[lane=machinec] at (-0.08, -4.0) {Machines\\\mdseries verify};
\foreach \i/\txt in {
  0/{Seal: the Setup cannot change.},
  1/{Lean audit: standard axioms only.},
  3/{Calibration proved. Seal: the challenge.},
  4/{Lean audit keeps the best solution of each side.},
  6/{Seal: the claim with its review, or the solution.},
  7/{Build: levels and Lean names from the records.}}
  \node[cell=machinec, minimum height=1.5cm] at (\i*\cw, -4.0) {\txt};
\node[lane=peoplec] at (-0.08, -5.65) {People\\\mdseries judge};
\foreach \i/\txt in {
  0/{Compare the model with its source; freeze it.},
  3/{Review it: optional.},
  6/{Judge what matters; merge.},
  7/{Merge the paper.}}
  \node[cell=peoplec, minimum height=1.15cm] at (\i*\cw, -5.65) {\txt};
\draw[flow] (6*\cw+0.85, -6.85) -- ++(0, -0.3) -| (2*\cw+0.85, -6.85);
\node[note] at (4*\cw+0.85, -7.32)
  {the next survey starts from the sealed results};
\end{tikzpicture}}
\caption{\textbf{Agents propose, machines verify, people judge.} The stages
that take a source to sealed results and a paper, and who does the work of
each. \textcolor{agentc}{Blue} cells are agent runs, each with one role and a
fresh context. \textcolor{machinec}{Green} cells are checks that no agent can
influence. \textcolor{peoplec}{Orange} cells are decisions left to people. The
grey row on top decides which step comes next (\cref{sec:steps}). A solution
of a sealed challenge skips stage~6, because its statement is the
challenge's own.}
\label{fig:loop}
\end{figure}

LoopGT has a domain-independent core and a \emph{domain pack} for each
model. The core provides predicates for stating results, an audit of Lean
proofs and the code that runs the agents. A pack contains the definitions
of a game, the theorems reproduced from the source and the research that
follows. \Cref{fig:loop} shows how one pack grows. A single command,
\code{auto-paper}, can run the stages from a source to a pull request.
Each stage can also run on its own. A \emph{profile} sets how many
questions to pursue and how much effort to devote to each. For example,
the default profile takes up to four questions in order of survey rank,
while \code{deep} concentrates up to five rounds of proof search on one
question. \Cref{tab:profiles} gives the limits for all four profiles.

\subsection{From a source to open questions}
\label{sec:model}

Each agent run has a single role and a fresh context. The \emph{Modeler}
writes the definitions and theorem statements of the source in Lean. These
form its \emph{Setup}. A \emph{Setup Reviewer} compares the definitions
with the source one by one. Once the review passes, the system seals the
Setup by recording the hashes of its files. The \emph{Prover} must then
prove the selected theorems without changing their statements. On the
congestion games of \citet{ck05}, for example, the Prover reproduced the
eight theorems of Section~3 on a single model.

A \emph{Researcher} surveys the literature for questions on the model and
nearby variants. A \emph{Reviewer} checks which questions are precise and
still open, and ranks them without seeing the Researcher's ranking.
LoopGT's question register uses a single sequence of permanent numbers
across all domains, starting at Q1. Each challenge cites the source of
every published bound it uses as a baseline.

A researcher can instead supply a short statement giving the question,
definitions, references and what would count as an answer.
\Cref{app:statement} reproduces the input for the maximin-share problem.
A Reviewer first searches for answers and for the best bounds on each side.
If the question is open, it can use an existing model or a new one calibrated
against known results.

\subsection{Challenges and their calibration}
\label{sec:challenges}

A challenge specifies what a proof must establish. For a conjecture, a
solution proves the statement or its negation. For a worst-case bound, a
domain supplies a family of games, standing assumptions $\mathrm{valid}$, a
condition $\mathrm{cond}$ and a relation $\mathit{exceeds}(G,b)$. In the
case of a price of anarchy, the relation can ask whether some equilibrium
costs more than $b$ times the cost of some feasible profile. This comparison
also makes sense when the minimum cost is zero.

For a published upper bound $c_0$, the core defines
\[
  \mathrm{LowersUpperBound}(c,c_0) \;:=\;
  c<c_0 \;\wedge\; \forall G,\;
  \mathrm{valid}(G) \rightarrow \mathrm{cond}(G) \rightarrow
  \neg\,\mathit{exceeds}(G,c).
\]
For a lower bound approached in the limit, a solver proves that $c$ is
strictly above the published lower bound and that, for every $b<c$, some
valid game in the class exceeds $b$. For symmetric paving matroid congestion games the
published interval was $[13/9,17/7]$ \citep{hm26}. The lower side reads
\begin{codeblock}
def lowerBaseline : \(\mathbb{R}\) := 13 / 9\\
def lower (c : Rat) : Prop :=\\
\quad LoopGT.RaisesLowerBoundInLimit family IsPavingMatroidGame\\
\quad\quad sumExceeds (c : \(\mathbb{R}\)) lowerBaseline
\end{codeblock}
The solver supplies the rational value $c$ and its proof. The comparison
with $13/9$ is itself part of the proof.

Before the Modeler writes a challenge, a reviewer lists plausible
misreadings. The Modeler pairs them with small theorems about the actual
definitions, a Prover proves them and the Setup Reviewer examines the
coverage.

\paragraph{What a calibration can catch.}
The challenge for Q3 asks how the maximum-cost price of anarchy grows with
the number $N$ of players when each strategy uses at most $s$ facilities.
The \href{https://github.com/vectorsss/LoopGT/blob/\snapshot/domains/affine_congestion/runs/20261206T133544Z-setup_reviewer-claude-code-1e68/output.txt}{first review}
found that several tests would still pass if the lower-bound definition
lost the condition that the game have exactly $N$ players. The tests had
restated the condition themselves. The revision made the lower bound and
the tests use the same predicate. One test now uses the fact that a lone
player at equilibrium has minimum cost, alongside a three-player game with
ratio greater than one. Dropping the player count would admit the latter
game into the one-player class and invalidate the test. This repair
strengthened the calibration before the search began.

The maximin-share challenge illustrates a different risk. With three
identical goods worth one each to each of three agents, each agent can
receive two goods in \emph{some} allocation. No \emph{single} allocation
gives two goods to each agent. A calibration theorem checks that the
best simultaneous guarantee on this instance is exactly the full maximin
share.

\subsection{Solutions, claims and review}
\label{sec:solutions}

A \emph{solution} inherits its statement from a sealed, calibrated
challenge. The system generates the statement for the chosen side and
value, and checks that the submitted files agree with what it generated
apart from the proof. Several \emph{Solvers} can work in separate copies of
the repository. The audit checks each proof against the stated target and
inspects its axioms. The system retains the strongest verified solution on
each side of a round. A solution needs no further review of the inherited
statement.

A \emph{claim} has a statement of its own. The Researcher proposes the
statement and a proof together. A claimed generalisation must establish
strict weakening in Lean, and an improved bound must establish a strict
comparison. To claim that a quantity is bounded on a class of games, for
example, the Researcher must also show that the class contains a valid
game. The core expresses this requirement through its \emph{witness}
predicate. An \emph{Explorer} tries to refute the claim from its English
statement. The Reviewer searches the literature before reading the
Researcher's evidence, examines the formalisation and grades the result as
substantive, incremental or known. A substantive grade requires a second
blind review by a different model.

Some proofs are currently beyond the reach of automated formalisation.
For a sealed, calibrated challenge, an \emph{Informal Prover} can write
an argument in natural language as a sequence of lemmas that agents check
one by one. The ledger records the argument as informal. A later Lean
solution can establish the same result, possibly by a different proof.

\subsection{Choosing the next step}
\label{sec:steps}

The executor offers a list of possible next actions, runs the chosen action
and records its outcome. A fixed policy can plan a round of Solvers,
divide them between the two sides of a bound and repeat until the bounds
meet or the rounds run out. Alternatively, an \emph{Orchestrator} reads
the record and chooses an action. It can ask for more literature, seek
advice on failed attempts, concentrate the next round on one side or stop.
Both modes use the same proof checks. \Cref{sec:comparison} describes how
these choices played out on two questions.

\subsection{What the ledger records}
\label{sec:seals}

Each result has a public record linking its statement, proof, sources and
review history. A seal records dependencies, so a change to an imported
specification makes the seal stale. Subsequent surveys start from the
results in force. Two labels distinguish the evidence for a result from
the review of its meaning.

The \emph{trust level} records how the result was checked. L1 denotes a
Lean proof from the standard axioms alone. The framework can also record
exact certificates checked by a separate program (L4), numerical
observations (L5) and informal arguments examined by agents (I).
The \emph{review level} records who compared a specification with its
source. A result takes the lowest level among the specifications on which
it depends. A human review of the model alone therefore leaves a result at
level \emph{agent} when only agents have reviewed its statement. The
ledger reserves \emph{accepted} for results with human review and sign-off.

\paragraph{Writing up results.}
A \emph{Writer} can turn a group of results into a paper with proofs. A
second agent compares the prose with the Lean statements and requests
revisions. The build obtains theorem names and review levels from the
records. Readers can use these links to check the exposition against the
formal development. The repository includes papers on
\href{https://github.com/vectorsss/LoopGT/tree/main/loopgt_research_papers/affine_congestion_bounds}{maximum cost in congestion games}
and
\href{https://github.com/vectorsss/LoopGT/tree/main/loopgt_research_papers/strategyproof_budget_aggregation}{strategy-proof budget aggregation}.
The latest research papers from LoopGT are available at
\url{https://github.com/vectorsss/LoopGT/tree/main/loopgt_research_papers/}.

\section{Results}
\label{sec:results}

We began with four papers and one question. The papers concern congestion
games \citep{ck05}, pollution control \citep{pz03}, budget aggregation
\citep{bxl27} and learning in repeated games \citep{ccpw26}. The question
concerns fair division (\cref{app:statement}). Two follow-up questions on
budget aggregation were later supplied as statements on the existing model.
The first two papers predate profiles and used the limits now called
\code{full}. We used \code{standard} for the other three sources.
For the second budget aggregation follow-up (Q32), we raised the limit
from one Solver round to three. Two Solvers ran in parallel and the first
round settled the question.

\begin{table}[t]
\centering
\small
\caption{Selected improvements over published bounds. The prices of
anarchy (PoA) are for pure equilibria and nonnegative affine latencies.}
\label{tab:progress}
\setlength{\tabcolsep}{4pt}
\begin{tabularx}{\linewidth}{@{}>{\raggedright\arraybackslash}p{4.0cm}
  >{\raggedright\arraybackslash}p{4.05cm}
  >{\raggedright\arraybackslash}p{3.1cm}
  >{\raggedright\arraybackslash}X@{}}
\toprule
Problem & Published bounds & LoopGT & Progress \\
\midrule
Symmetric $k$-uniform PoA, total cost (Q7)
 & $[\lambda^*,1.4131]$ \newline\citep{jksu18}
 & $\lambda^*=1.35188\ldots$
 & Exact supremum over all $N,k$ \\ \addlinespace
Three-agent maximin share (Q18)
 & $[11/12,39/40]$ \newline\citep{fn22,fst21}
 & $[24/25,39/40]$
 & Interval narrowed by about~$74\%$ \\ \addlinespace
Symmetric paving matroid PoA, total cost (Q6)
 & $[13/9,17/7]$ \newline\citep{hm26}
 & $[158/107,11/5]$
 & Both bounds improved \\ \addlinespace
Symmetric series-parallel PoA, total cost (Q4)
 & $\ge 27/19$ \newline\citep{hm24}
 & $\ge 287/200$
 & Improved lower bound \\ \addlinespace
Maximum-cost PoA, coefficient of $\sqrt N$ (Q1)
 & $[1,\sqrt{5/2}]$ \newline\citep{ck05}
 & $1$
 & Exact leading constant \\
\bottomrule
\end{tabularx}
\end{table}

\paragraph{Scope of the results.}
The December 2026 snapshot contains 26 sealed results. All have Lean
proofs using only the standard axioms (trust level L1). A person compared
the first two models with their sources, and agents reviewed the other
models and the statements of the challenges and claims, so every result
has review level \emph{agent}.

\Cref{tab:progress} summarises five improvements.
\Cref{app:results} accounts for the 26 records, including successive
improvements to the same bound. Two searches can start from the same
state of the mathematics and take different routes. In the two cases
described in \cref{sec:comparison}, the fixed policy pursued both sides
of a bound, while the Orchestrator stopped early on one question and
concentrated the available budget on a single proof on the other.

\subsection{The price of anarchy of symmetric \texorpdfstring{$k$}{k}-uniform games}
\label{sec:kuniform}

In a congestion game, each of $N$ players chooses a set of resources.
A resource used by $x$ players costs each of them $f_e(x)=a_e x+b_e$,
where $a_e,b_e\geq 0$. Write $\Sum(A)$ for the sum of the players' costs
at a profile $A$. The pure price of anarchy compares the cost of a worst
pure Nash equilibrium with the minimum cost. Over all affine congestion
games it is $5/2$ \citep{ck05}.

In a symmetric $k$-uniform game every player may choose any $k$ resources.
\citet{jksu18} found a tight asymptotic bound $\lambda^*=1.35188\ldots$
as the number of players grows. For all finite instances their upper bound
was $1.4131$. Could a game with few players have a worse equilibrium than
any of the large examples approaching $\lambda^*$?

The challenge (Q7) takes $\lambda^*$ to be the supremum of the ratios
in the two-parameter construction of \citet[Section~6]{jksu18}.
Solvers first lowered the upper bound to $250/179$, then to $2000/1469$.
In a later search, two further steps gave $800/591$ and $125413/92769$.
The remaining gap was small enough to suggest looking for equality in
the argument itself.

\begin{theorem}[\leanproof{AffineCongestion/Claims/KUniformSymmetricUpper1072741752Over793515661/Main}{256}]\label{thm:uniform}
For every symmetric $k$-uniform congestion game with nonnegative affine
costs, every pure Nash equilibrium $A$ and every feasible profile $P$ satisfy
\[
  \Sum(A) \leq \lambda^* \Sum(P).
\]
\end{theorem}

Together with the lower-bound construction of \citet{jksu18}, the inequality
gives the exact supremum $\lambda^*$ over all $N$ and $k$. The worst case
for prescribed $N$ and $k$ is a finer question.

\paragraph{How the bounds meet.}
Write $L(\alpha,\beta)$ for the ratio in equation~(12) of
\citet{jksu18}. Put $d^2=1-1/\beta$. For fixed $\beta>1$, maximising
$L$ over $\alpha>1$ amounts to minimising
$1/(\alpha-1)+(\alpha-1)d^2$. The minimum occurs at
$\alpha=1+1/d$. Substitution gives
\[
  \mu^* = 1-\frac{1}{\lambda^*}
    = \max_{0\leq d\leq 1}\frac{3d^2-2d^4}{d^2+2d+2}.
\]
The upper-bound proof starts with a different observation. Each player
can exchange a chosen resource for any unused one. At equilibrium the
largest latency a player pays is therefore a lower bound on the latency
she would face on joining any resource outside her strategy.

The proof groups players by whether this threshold exceeds a level $t$.
Counting their uses of a resource and integrating the resulting inequalities
over $t$ gives a bound on the contribution of each resource to
$\Sum(A)-\Sum(P)$. On summing, the terms from the count have nonpositive
total and the remaining allowance is $\mu\Sum(A)$. The tight polynomial
condition for an overloaded resource is
\[
  2d^4-(3-\mu)d^2+2\mu d+2\mu\geq 0 \qquad(d\geq 0).
\]
Rearranging shows why $\mu^*$ works. On $[0,1]$ this is precisely the
inequality from the maximisation above. For $d\geq1$ the same fraction
is at most $1/5$, its value at $1$. Thus the upper-bound argument uses
the constant supplied by the lower-bound family itself.

\paragraph{The sealed value.}
The challenge takes rational values, so the sealed solution is the upper
bound $1072741752/793515661$, approximately $2.45\cdot10^{-19}$ above
$\lambda^*$. Its proof establishes \cref{thm:uniform} itself, in the lemma
\code{sumCost_le}, and derives the rational bound from it.

\subsection{The maximin share of three agents}
\label{sec:mms}

Suppose three agents must divide a finite set of indivisible goods. Each
agent values a bundle at the sum of her nonnegative values for its items.
Her \emph{maximin share} (MMS) is the largest value she can guarantee by
partitioning the goods into three bundles and taking the least valuable
one. Write $\rho$ for the largest fraction of their respective shares that
all three agents can always receive in a single allocation.

\citet{fn22} obtained a guarantee of $11/12$, even with a designated agent
receiving her full proportional share. For the question here we ask only
for a common MMS guarantee. A nine-item example of \citet{fst21} rules out
any guarantee above $39/40$. Starting from the statement in
\cref{app:statement}, LoopGT represented the problem as an upper bound on
the worst shortfall $1-\rho$. The first solution reduced the shortfall
from $1/12$ to $1/22$. A later solution reduced it to $1/25$.

\begin{theorem}[\leanproof{MaximinShare/Claims/MmsThreeAgentsGoodsUpper1Over25/Proof}{70}]\label{thm:mms}
For any three agents with additive, nonnegative valuations over a finite
set of indivisible goods, there is an allocation giving each agent at least
$24/25$ of her maximin share.
\end{theorem}

This leaves $24/25\leq\rho\leq39/40$. The width of the interval falls
from $7/120$ to $3/200$, a reduction of about $74\%$.

\paragraph{From allocations to intersections.}
For each agent choose a partition attaining her MMS. If her share is
positive, rescale her item values separately within each of her three
bundles so that each bundle is worth $25$. Each multiplier is at most
$25/\mathrm{MMS}$ for that agent. Thus a bundle worth $24$ in the new
values meets the desired guarantee in the original values. An agent with
zero MMS accepts every bundle. The formal proof adds three auxiliary
items valued only by such agents and discards them at the end.

Suppose no allocation gives everyone $24$ in the normalised instance.
In any one agent's partition, each of the other two agents accepts at
least one bundle, since each values the whole set at $75$. If they accepted
distinct bundles, the owner could take the remaining one. Thus both accept
the same bundle and no other. Each must value that bundle at more than
$75-2\cdot24=27$.

Two partitions cut the goods into nine cells. A case analysis shows that
either the two distinguished bundles have a small overlap, measured across
the three valuations, or the cells follow one of three exceptional patterns.
If all three overlaps are small, the bundles cannot fit within the total
value available. For combinations involving an exceptional pattern,
separate case trees on the 27 cells of all three partitions yield the
contradictions. Lean checks the branches and their exact integer
multipliers. These trees account for much of the roughly 21{,}500 lines
of the proof.

\subsection{Strategy-proof budget aggregation}
\label{sec:budget}

Each voter reports a division of a unit budget among $m$ projects. Voters
measure distance from their ideal divisions in a common norm. A mechanism
is \emph{strategy-proof} if no voter benefits by misreporting,
\emph{unanimous} if it returns a common report, and \emph{proportional}
if, when each voter puts the whole budget on one project, each project
receives its fraction of the votes \citep{fppv21}. Sign proportionality
relaxes the last requirement to positive shares for projects with positive
support on these profiles.

For $m\geq3$, $n\geq2$ voters and a strictly convex norm, \citet{bxl27}
show that strategy-proofness, Pareto efficiency and even sign
proportionality are incompatible. What happens if we weaken Pareto
efficiency to unanimity and ask for proportionality?

\paragraph{Three questions on one model.}
For two voters with Euclidean preferences, the three requirements are
incompatible with three projects (Q20) but compatible with four (Q31).
Q32 asks how far these results extend.

\begin{theorem}[\leanproof{BudgetAggregation/Claims/ProportionalUnanimousFourProjectsProof/Proof}{61}]\label{thm:budget}
With three projects, the Euclidean norm and every even number $n\geq2$
of voters, no mechanism is strategy-proof, unanimous and proportional.
With four projects, every norm invariant under permutations of the projects
and every $n\geq1$, a strategy-proof, unanimous, anonymous and proportional
mechanism exists.
\end{theorem}

For the first part, split $2k$ voters into two equal groups. Have each
group submit a common report. Changing the first group's report one voter
at a time cannot improve the outcome for a voter with the original ideal,
by strategy-proofness at each step. The two groups thus induce a
strategy-proof two-voter mechanism. It inherits unanimity and
proportionality, contradicting the result of Q20. The Lean proof imports
the two-voter argument directly.

For the second part, represent a division by three numbers. For each of
the three ways to split the four projects into two pairs, take the total
share of the pair containing the first project minus the share of the
other pair. In each coordinate take the median of the $n$ reports and the
$n+1$ fixed values $-1+2j/n$, $0\leq j\leq n$. The proof shows that the
three medians give a feasible division. When each voter supports a single
project the coordinates are all $-1$ or $1$, and the medians equal the
coordinate means, giving proportionality.

A separate claim shows why the fairness condition matters. With three
projects and any norm, there is a strategy-proof, unanimous and anonymous
mechanism satisfying sign proportionality. With Pareto efficiency retained,
Q22 rules out strategy-proofness together with proportionality for
\emph{every} common norm when $m,n\geq3$. This includes the $\ell_1$ and
$\ell_\infty$ cases of \citet{brandt} and the strictly convex case of
\citet{bxl27} in that range.

\subsection{Pollution control and the allocation of costs}
\label{sec:pollution}

In the differential game of \citet{pz03}, emissions accumulate in a common
stock of pollution. Each player pays a quadratic cost for cutting emissions
and suffers damage proportional to the stock. Cooperation minimises total
discounted cost. How should players share this cost, and what if cooperation
ends early?

The answer depends on the equilibrium used to value noncooperation. Take
the feedback Nash equilibrium in which emissions are constant in the
stock. The model allows each player's emissions to range from zero to an
individual capacity. When a lower bound binds, the allocation of costs
can require transfers even if the players follow the cooperative plan.

\begin{theorem}[\leanproof{PollutionShapley/Claims/ShapleySidePayments/Proof}{527}]\label{thm:pollution}
In every subgame of this model, with the constant feedback equilibrium
as the reference, player $i$'s Shapley cost equals her own cost under the
cooperative emissions plus a constant transfer $\tau_i$. The transfers
sum to zero. A player with a larger emission capacity never pays a larger
transfer. The instantaneous Shapley cost allocation is nonnegative for
every player when $n\leq4$. For each $n\geq5$ some game gives a player a
negative allocation at time zero.
\end{theorem}

A negative allocation means that a player receives more than her
instantaneous cooperative cost. There is also a sharp bound on the total
cost of noncooperation. With $n$ players the constant equilibrium can cost
up to $n^2/(2n-1)$ times the cooperative optimum, and some game attains
this ratio for every $n$. Under the interior condition of \citet{pz03}
the sharp bound is instead $2-2/n+1/n^2$, which stays below two.

A separate solution establishes the cost
version of the condition of \citet{yeung06} in this model. If cooperation
ends at any time and the players revert to the constant equilibrium, each
player's total discounted cost is at most what she would have paid under
noncooperation from the outset.

Q10 gives an example with a stationary feedback equilibrium that depends
on the stock. How would using such an equilibrium as the reference change
the Shapley allocation (Q16)?

\subsection{Repeated potential games with recall}
\label{sec:repeated}

In an exact potential game a single function tracks each player's gain
from a unilateral change of action. In a repeated game, changing today's
action can change what other players do tomorrow. Does a stage potential
still yield a potential for changes of strategy?

In the model of \citet{ccpw26}, at least two players share a finite,
nonempty action set. Stationary strategies can depend on the last $m$
action profiles, and future payoffs have discount factor $\delta\in[0,1)$.
A Markov potential must track unilateral changes in continuation payoffs
from every initial state. Lemma~1 of the paper asserts that the potential
property carries over to the repeated game. Checking the definitions led
to a counterexample on the formal model and then to a more general claim.

\begin{samepage}
\begin{theorem}[\leanproof{AlgorithmicCollusion/Claims/MarkovPotentialCharacterisation/Proof}{83}]\label{thm:repeated}
Suppose the stage game has an exact potential. In the model above, the
unperturbed repeated game is a Markov potential game in the sense of
\citet[Definition~2]{ccpw26} if and only if $m=0$, $\delta=0$, or for
every pair of players $i,j$ the difference $u_i(a)-u_j(a)$ is constant
over all stage action profiles $a$.
\end{theorem}
\end{samepage}

The identical-interest case is related to the sufficient conditions of
\citet{leonardos}. For the necessity argument with positive recall and
discounting, the proof compares four strategy profiles in a cycle. One
player reacts to another's previous action. If a potential exists, the
changes it records must sum to zero around the cycle. This forces the
payoff differences in the theorem to be constant.

For the Prisoners' dilemma in Appendix~B of \citet{ccpw26} the condition
fails at every positive gain parameter when $m\geq1$ and $\delta>0$.
The case with gain one is closely related to the noiseless example in
\citet[Game~1]{zhang}. The discrepancy concerns a step in the argument
for convergence. Whether the state-dependent smoothed best response
dynamics converge to the set of rest points remains a separate challenge
(Q33).

\section{Discussion and outlook}
\label{sec:discussion}

The ability to generate and verify mathematical results at scale changes
how researchers can spend their time. In LoopGT, once a challenge has
been formalised and its definitions calibrated, any number of agents or
researchers can work on it independently. Successive solutions may improve
a bound many times while the underlying mathematical question remains
fixed. Lean checks each proof, leaving researchers to judge whether the
model captures the intended setting, whether the right questions are being
asked, and which results matter. As \citet{cogentic} observe, the rate at
which agents produce mathematical arguments can exceed the rate at which
experts can read them. Formal verification addresses part of this problem.
Understanding why a result holds, recognising the ideas that make its
proof work, and seeing where else they might apply remain central to
mathematical research.

Our long-term goal is to build an open, growing collection of formal
models, theorems and research questions across game theory. We envisage a
setting in which researchers can introduce a model, contribute an open
problem, improve an existing result or pursue a new direction suggested by
earlier work. Anyone can already run the Solvers on an open challenge, with
Claude Code, Codex or the Antigravity CLI, or submit a proof by hand, as a
pull request that machines alone check. As reasoning models and automated
theorem provers improve, questions that have resisted previous attempts can
be revisited on the same formal foundations. We plan to extend LoopGT to auctions, matching
and further areas of mechanism design, and to broaden the range of
mathematical and computational questions that the framework can express.
We hope that a result contributed today will become a lemma in the
solution of a question its author never thought to ask.

\clearpage
\begingroup
\renewcommand{\bibfont}{\raggedright}
\setlength{\bibsep}{4pt plus 1pt minus 1pt}
\bibliographystyle{plainnat}
\bibliography{references}

\begin{thebibliography}{30}
\providecommand{\natexlab}[1]{#1}
\providecommand{\url}[1]{\texttt{#1}}
\expandafter\ifx\csname urlstyle\endcsname\relax
  \providecommand{\doi}[1]{doi: #1}\else
  \providecommand{\doi}{doi: \begingroup \urlstyle{rm}\Url}\fi

\bibitem[Bai et~al.(2027)Bai, Xu, and Li]{bxl27}
Xindi Bai, Genjiu Xu, and Wenzhong Li.
\newblock Strategy-proofness, {Pareto} efficiency, and sign proportionality in
  budget aggregation with strictly convex norm-induced preferences: An
  impossibility result.
\newblock \emph{Games and Economic Behavior}, 162:\penalty0 104086, 2027.
\newblock \doi{10.1016/j.geb.2026.104086}.

\bibitem[Bei et~al.(2026)Bei, Ma, Jing, Fu, and Tang]{econcs}
Xiaohui Bei, Jiajun Ma, Zhan Jing, Hongfei Fu, and Zhihao~Gavin Tang.
\newblock {EconCSLib}: A {Lean} library for computational economics and
  {AI}-assisted research, 2026.
\newblock \href{https://arxiv.org/abs/2606.16144}{arXiv:2606.16144}.

\bibitem[Brandt et~al.(2025)Brandt, Greger, Segal-Halevi, and
  Suksompong]{brandt}
Felix Brandt, Matthias Greger, Erel Segal-Halevi, and Warut Suksompong.
\newblock Optimal budget aggregation with star-shaped preference domains.
\newblock \emph{Mathematics of Operations Research}, 2025.
\newblock \doi{10.1287/moor.2024.0723}.
\newblock \href{https://arxiv.org/abs/2402.15904v3}{arXiv:2402.15904v3}.

\bibitem[Cai et~al.(2026)Cai, Gupta, Jiang, Liaw, Mehta, Velegkas, and
  Wang]{cogentic}
Yang Cai, Vineet Gupta, Yanchen Jiang, Christopher Liaw, Aranyak Mehta,
  Grigoris Velegkas, and Di~Wang.
\newblock Cogentic: Multi-agent orchestration for automated proof discovery,
  2026.
\newblock \href{https://arxiv.org/abs/2609.40324}{arXiv:2609.40324}.

\bibitem[Cartea et~al.(2026)Cartea, Chang, Penalva, and Waldon]{ccpw26}
{\'A}lvaro Cartea, Patrick Chang, Jos{\'e} Penalva, and Harrison Waldon.
\newblock Algorithmic collusion and a folk theorem from learning with bounded
  rationality.
\newblock \emph{Games and Economic Behavior}, 157:\penalty0 1--21, 2026.
\newblock \doi{10.1016/j.geb.2025.11.012}.

\bibitem[Christodoulou and Koutsoupias(2005)]{ck05}
George Christodoulou and Elias Koutsoupias.
\newblock The price of anarchy of finite congestion games.
\newblock In \emph{Proceedings of the 37th Annual {ACM} Symposium on Theory of
  Computing ({STOC} 2005)}, pages 67--73, 2005.
\newblock \doi{10.1145/1060590.1060600}.

\bibitem[de~Jong et~al.(2018)de~Jong, Kern, Steenhuisen, and Uetz]{jksu18}
Jasper de~Jong, Walter Kern, Berend Steenhuisen, and Marc Uetz.
\newblock The asymptotic price of anarchy for $k$-uniform congestion games.
\newblock In \emph{Approximation and Online Algorithms ({WAOA} 2017)}, Lecture
  Notes in Computer Science, pages 317--328. Springer, 2018.
\newblock \doi{10.1007/978-3-319-89441-6_23}.

\bibitem[de~Moura and Ullrich(2021)]{lean4}
Leonardo de~Moura and Sebastian Ullrich.
\newblock The {Lean} 4 theorem prover and programming language.
\newblock In \emph{Automated Deduction -- {CADE} 28}, Lecture Notes in Computer
  Science, pages 625--635. Springer, 2021.
\newblock \doi{10.1007/978-3-030-79876-5_37}.

\bibitem[Feige and Norkin(2022)]{fn22}
Uriel Feige and Alexey Norkin.
\newblock Improved maximin fair allocation of indivisible items to three
  agents, 2022.
\newblock \href{https://arxiv.org/abs/2205.05363}{arXiv:2205.05363}.

\bibitem[Feige et~al.(2021)Feige, Sapir, and Tauber]{fst21}
Uriel Feige, Ariel Sapir, and Laliv Tauber.
\newblock A tight negative example for {MMS} fair allocations.
\newblock In \emph{Web and Internet Economics ({WINE} 2021)}, volume 13112 of
  \emph{Lecture Notes in Computer Science}, pages 355--372. Springer, 2021.
\newblock \doi{10.1007/978-3-030-94676-0_20}.
\newblock \href{https://arxiv.org/abs/2104.04977}{arXiv:2104.04977}.

\bibitem[Firsching et~al.(2026)Firsching, Lezeau, Mercuri, Horv{\'a}th,
  Dillies, S{\"o}nne, Wieser, Zhang, Hubert, {Ag{\"u}era y Arcas}, and
  Kohli]{formalconjectures}
Moritz Firsching, Paul Lezeau, Salvatore Mercuri, Mikl{\'o}s~Z. Horv{\'a}th,
  Ya{\"e}l Dillies, Calle S{\"o}nne, Eric Wieser, Fred Zhang, Thomas Hubert,
  Blaise {Ag{\"u}era y Arcas}, and Pushmeet Kohli.
\newblock Formal conjectures: An open and evolving benchmark for verified
  discovery in mathematics, 2026.
\newblock \href{https://arxiv.org/abs/2605.13171}{arXiv:2605.13171}.

\bibitem[Freeman et~al.(2021)Freeman, Pennock, Peters, and Vaughan]{fppv21}
Rupert Freeman, David~M. Pennock, Dominik Peters, and Jennifer~Wortman Vaughan.
\newblock Truthful aggregation of budget proposals.
\newblock \emph{Journal of Economic Theory}, 193:\penalty0 105234, 2021.
\newblock \doi{10.1016/j.jet.2021.105234}.

\bibitem[Gottweis et~al.(2025)Gottweis, Weng, Daryin, Tu, Sirkovic, Myaskovsky,
  et~al.]{coscientist}
Juraj Gottweis, Wei-Hung Weng, Alexander Daryin, Tao Tu, Petar Sirkovic, Artiom
  Myaskovsky, et~al.
\newblock Accelerating scientific discovery with {Co-Scientist}, 2025.
\newblock \href{https://arxiv.org/abs/2502.18864}{arXiv:2502.18864}.

\bibitem[Hao and Michini(2021)]{hm21}
Bainian Hao and Carla Michini.
\newblock Inefficiency of pure {Nash} equilibria in series-parallel network
  congestion games, 2021.
\newblock URL \url{https://optimization-online.org/2021/11/8685/}.
\newblock Optimization Online preprint.

\bibitem[Hao and Michini(2024)]{hm24}
Bainian Hao and Carla Michini.
\newblock The price of anarchy in series-parallel network congestion games.
\newblock \emph{Mathematical Programming}, 203:\penalty0 499--529, 2024.
\newblock \doi{10.1007/s10107-022-01803-w}.

\bibitem[Hao and Michini(2026)]{hm26}
Bainian Hao and Carla Michini.
\newblock Price of anarchy in paving matroid congestion games.
\newblock \emph{ACM Transactions on Economics and Computation}, 14\penalty0
  (3):\penalty0 1--25, 2026.
\newblock \doi{10.1145/3787968}.

\bibitem[Jiang et~al.(2023)Jiang, Welleck, Zhou, Lacroix, Liu, Li, Jamnik,
  Lample, and Wu]{dsp}
Albert~Q. Jiang, Sean Welleck, Jin~Peng Zhou, Timoth{\'e}e Lacroix, Jiacheng
  Liu, Wenda Li, Mateja Jamnik, Guillaume Lample, and Yuhuai Wu.
\newblock Draft, sketch, and prove: Guiding formal theorem provers with
  informal proofs.
\newblock In \emph{International Conference on Learning Representations ({ICLR}
  2023)}, 2023.
\newblock \href{https://openreview.net/pdf?id=SMa9EAovKMC}{OpenReview}.
  \href{https://arxiv.org/abs/2210.12283}{arXiv:2210.12283}.

\bibitem[Leonardos et~al.(2022)Leonardos, Overman, Panageas, and
  Piliouras]{leonardos}
Stefanos Leonardos, Will Overman, Ioannis Panageas, and Georgios Piliouras.
\newblock Global convergence of multi-agent policy gradient in {Markov}
  potential games.
\newblock In \emph{International Conference on Learning Representations ({ICLR}
  2022)}, 2022.
\newblock \href{https://openreview.net/pdf?id=gfwON7rAm4}{OpenReview}.
  \href{https://arxiv.org/abs/2106.01969}{arXiv:2106.01969}.

\bibitem[Lu et~al.(2024)Lu, Lu, Lange, Foerster, Clune, and Ha]{aiscientist}
Chris Lu, Cong Lu, Robert~Tjarko Lange, Jakob Foerster, Jeff Clune, and David
  Ha.
\newblock The {AI} {Scientist}: Towards fully automated open-ended scientific
  discovery, 2024.
\newblock \href{https://arxiv.org/abs/2408.06292}{arXiv:2408.06292}.

\bibitem[Novikov et~al.(2025)Novikov, V{\~u}, Eisenberger, Dupont, Huang,
  Wagner, Shirobokov, Kozlovskii, Ruiz, Mehrabian, Kumar, See, Chaudhuri,
  Holland, Davies, Nowozin, Kohli, and Balog]{alphaevolve}
Alexander Novikov, Ng{\^a}n V{\~u}, Marvin Eisenberger, Emilien Dupont, Po-Sen
  Huang, Adam~Zsolt Wagner, Sergey Shirobokov, Borislav Kozlovskii, Francisco
  J.~R. Ruiz, Abbas Mehrabian, M.~Pawan Kumar, Abigail See, Swarat Chaudhuri,
  George Holland, Alex Davies, Sebastian Nowozin, Pushmeet Kohli, and Matej
  Balog.
\newblock {AlphaEvolve}: A coding agent for scientific and algorithmic
  discovery, 2025.
\newblock \href{https://arxiv.org/abs/2506.13131}{arXiv:2506.13131}.

\bibitem[Petrosjan and Zaccour(2003)]{pz03}
Leon Petrosjan and Georges Zaccour.
\newblock Time-consistent {Shapley} value allocation of pollution cost
  reduction.
\newblock \emph{Journal of Economic Dynamics and Control}, 27\penalty0
  (3):\penalty0 381--398, 2003.
\newblock \doi{10.1016/S0165-1889(01)00053-7}.

\bibitem[Romera-Paredes et~al.(2024)Romera-Paredes, Barekatain, Novikov, Balog,
  Kumar, Dupont, Ruiz, Ellenberg, Wang, Fawzi, Kohli, and Fawzi]{funsearch}
Bernardino Romera-Paredes, Mohammadamin Barekatain, Alexander Novikov, Matej
  Balog, M.~Pawan Kumar, Emilien Dupont, Francisco J.~R. Ruiz, Jordan~S.
  Ellenberg, Pengming Wang, Omar Fawzi, Pushmeet Kohli, and Alhussein Fawzi.
\newblock Mathematical discoveries from program search with large language
  models.
\newblock \emph{Nature}, 625\penalty0 (7995):\penalty0 468--475, 2024.
\newblock \doi{10.1038/s41586-023-06924-6}.

\bibitem[Senge(2026)]{laif}
Sebastian Senge.
\newblock {LAIF}: Autoresearch for the rest of us. {A} framework for open
  computational problems, with its results of {October} and {November} 2026,
  2026.
\newblock \href{https://arxiv.org/abs/2612.01141}{arXiv:2612.01141}.

\bibitem[{Soltani Moakhar} et~al.(2026){Soltani Moakhar}, Gholami, Springer,
  JafariRaviz, and Hajiaghayi]{theo}
Arshia {Soltani Moakhar}, Iman Gholami, Max Springer, Mahdi JafariRaviz, and
  MohammadTaghi Hajiaghayi.
\newblock Beyond the library: An agentic framework for autoformalizing research
  mathematics, 2026.
\newblock \href{https://arxiv.org/abs/2606.31134}{arXiv:2606.31134}.

\bibitem[{The mathlib Community}(2020)]{mathlib}
{The mathlib Community}.
\newblock The {Lean} mathematical library.
\newblock In \emph{Proceedings of the 9th {ACM} {SIGPLAN} International
  Conference on Certified Programs and Proofs ({CPP} 2020)}, pages 367--381,
  2020.
\newblock \doi{10.1145/3372885.3373824}.

\bibitem[Tyurin et~al.(2026)Tyurin, Pham, Khrulkov, and Oseledets]{longtails}
Alexander Tyurin, QuocViet Pham, Valentin Khrulkov, and Ivan Oseledets.
\newblock {LongTails}: Automated research in optimization, 2026.
\newblock \href{https://arxiv.org/abs/2611.13872}{arXiv:2611.13872}.

\bibitem[Wu et~al.(2022)Wu, Jiang, Li, Rabe, Staats, Jamnik, and
  Szegedy]{autoformalization}
Yuhuai Wu, Albert~Q. Jiang, Wenda Li, Markus~N. Rabe, Charles Staats, Mateja
  Jamnik, and Christian Szegedy.
\newblock Autoformalization with large language models.
\newblock In \emph{Advances in Neural Information Processing Systems ({NeurIPS}
  2022)}, volume~35, pages 32353--32368, 2022.
\newblock \doi{10.52202/068431-2344}.
\newblock \href{https://arxiv.org/abs/2205.12615}{arXiv:2205.12615}.

\bibitem[Yang et~al.(2023)Yang, Swope, Gu, Chalamala, Song, Yu, Godil, Prenger,
  and Anandkumar]{leandojo}
Kaiyu Yang, Aidan~M. Swope, Alex Gu, Rahul Chalamala, Peiyang Song, Shixing Yu,
  Saad Godil, Ryan Prenger, and Anima Anandkumar.
\newblock {LeanDojo}: Theorem proving with retrieval-augmented language models.
\newblock In \emph{Advances in Neural Information Processing Systems ({NeurIPS}
  2023)}, volume~36, pages 21573--21612, 2023.
\newblock \doi{10.52202/075280-0944}.
\newblock \href{https://arxiv.org/abs/2306.15626}{arXiv:2306.15626}.

\bibitem[Yeung(2006)]{yeung06}
David W.~K. Yeung.
\newblock An irrational-behavior-proof condition in cooperative differential
  games.
\newblock \emph{International Game Theory Review}, 8\penalty0 (4):\penalty0
  739--744, 2006.
\newblock \doi{10.1142/S0219198906001223}.

\bibitem[Zhang et~al.(2024)Zhang, Ren, and Li]{zhang}
Runyu Zhang, Zhaolin Ren, and Na~Li.
\newblock Gradient play in stochastic games: Stationary points, convergence,
  and sample complexity.
\newblock \emph{IEEE Transactions on Automatic Control}, 69\penalty0
  (10):\penalty0 6499--6514, 2024.
\newblock \doi{10.1109/TAC.2024.3387208}.
\newblock \href{https://arxiv.org/abs/2106.00198v5}{arXiv:2106.00198v5}.

\end{thebibliography}
\endgroup

\clearpage
\appendix

\section{Results in the December 2026 snapshot}
\label{app:results}

The \href{https://github.com/vectorsss/LoopGT/tree/\snapshot/results}{result index at revision \code{9f8feab}}
links each entry to its statement and evidence. \Cref{tab:records} groups
successive submissions to the same challenge. All entries have trust level
L1 and review level \emph{agent}. Of the six claims, one has status
\emph{approved} and five have status \emph{verified}. The 20 solutions
are \emph{verified}.

\begin{table}[ht]
\centering
\small
\caption{The 26 sealed records. Q numbers identify questions on the project
site. The last column counts individual results, including intermediate
bounds. A claim can answer a question without a solution being submitted to
its challenge.}
\label{tab:records}
\setlength{\tabcolsep}{4pt}
\begin{tabularx}{\linewidth}{@{}l >{\raggedright\arraybackslash}X r@{}}
\toprule
Source & Solutions by challenge & Count \\
\midrule
Congestion & Q1. Maximum-cost PoA is $(1+o(1))\sqrt N$. & 1 \\
 & Q3. With at most $s$ resources per strategy for fixed $s$, maximum-cost
 PoA is $N^{o(1)}$. & 1 \\
 & Q4. Symmetric series-parallel networks, total cost. Lower bound $287/200$. & 1 \\
 & Q6. Symmetric paving matroids, total cost. Lower bound $158/107$,
 upper bound $11/5$. & 2 \\
 & Q7. Symmetric $k$-uniform games, total cost. Upper bounds
 $250/179$, $2000/1469$ and $1072741752/793515661$ (\cref{thm:uniform}). & 3 \\
 & Q13. Symmetric series-parallel networks, maximum cost.
 For $\limsup_{N\to\infty}\mathrm{PoA}(N)$ the interval narrows from
 $[27/19,5/2]$ to $[57453/40000,2]$ \citep{hm21,hm24,ck05}. & 2 \\
\addlinespace
Pollution & Q9. Yeung's condition holds, including when an emission bound binds. & 1 \\
 & Q10. A stock-dependent stationary feedback Nash equilibrium exists in some game. & 1 \\
 & Q11. The cooperative game with the von Neumann--Morgenstern
 characteristic function is convex. & 1 \\
\addlinespace
Budget & Q19. With the Euclidean norm, $m\geq4$ projects and $n\geq3$
 voters, strategy-proofness and Pareto efficiency imply dictatorship. & 1 \\
 & Q20. With the Euclidean norm, $n=2$ and $m=3$, strategy-proofness,
 unanimity and proportionality are incompatible. & 1 \\
 & Q22. For every common norm and $m,n\geq3$, strategy-proofness,
 Pareto efficiency and proportionality are incompatible. & 1 \\
 & Q31. The three properties of Q20 are compatible at $n=2$, $m=4$. & 1 \\
 & Q32. The three- and four-project results of \cref{thm:budget}. & 1 \\
\addlinespace
Fair division & Q18. Upper bounds $1/22$ and $1/25$ on the gap $1-\rho$. & 2 \\
\midrule
Source & Independently reviewed claims & Count \\
\midrule
Congestion & Q2. Symmetric maximum-cost PoA equals $(5N+1)/(2N+2)$ for
 $N\geq3$, $5/3$ for $N=2$ and $1$ for $N=1$ \citep[previous upper bound $5/2$]{ck05}. & 1 \\
Pollution & For the constant feedback equilibrium, the sharp total-cost
 ratio to cooperation is $n^2/(2n-1)$ for $n$ players. & 1 \\
 & Switching from the constant equilibrium to the minimax characteristic
 function shifts each Shapley cost by a player-specific constant. & 1 \\
 & Constant transfers and the sign of the instantaneous allocation
 (\cref{thm:pollution}). & 1 \\
Budget & With three projects and any norm, a strategy-proof, unanimous,
 anonymous and sign-proportional mechanism exists. & 1 \\
Repeated games & The Markov potential characterisation of \cref{thm:repeated}. & 1 \\
\midrule
Total & 20 solutions and six claims & 26 \\
\bottomrule
\end{tabularx}
\end{table}

\clearpage
\section{Runs and search decisions}
\label{app:runs}

\begingroup
\small
\setlength{\parskip}{3pt}
\setlength{\intextsep}{7pt}
\captionsetup[table]{skip=4pt}
\begin{table}[ht]
\centering
\small
\caption{Default limits for \code{auto-paper} from the
\href{https://github.com/vectorsss/LoopGT/blob/\snapshot/agents/profiles.json}{profile settings}.
The review limit applies separately to the Setup and to each challenge.
Solver rounds are per challenge. Independent claims have their own limit
of five review rounds.}
\label{tab:profiles}
\begin{tabular*}{\linewidth}{@{\extracolsep{\fill}}lrrrr@{}}
\toprule
Profile & Challenges & Review rounds & Solvers per round & Solver rounds \\
\midrule
\code{lite} & 2 & 2 & 1 & 1 \\
\code{standard} & 4 & 2 & 2 & 1 \\
\code{full} & All & 3 & 2 & 2 \\
\code{deep} & 1 & 3 & 3 & 5 \\
\bottomrule
\end{tabular*}
\end{table}

\begin{table}[ht]
\centering
\small
\caption{Progress by source. Tokens are in weighted millions. Hours sum
individual durations, including concurrent runs. All sealed challenges are
calibrated.}
\label{tab:summary}
\begin{tabularx}{\linewidth}{@{}Xrrrrrrr@{}}
\toprule
 & & \multicolumn{2}{c}{Challenges} & & & & \\
\cmidrule(lr){3-4}
Source & Questions & Created & Sealed & Results & Runs & Tokens & Hours \\
\midrule
Congestion games & 9 & 9 & 8 & 11 & 130 & 77.61 & 27.48 \\
Pollution control & 8 & 4 & 4 & 6 & 88 & 50.71 & 10.59 \\
Budget aggregation & 14 & 6 & 6 & 6 & 57 & 35.64 & 10.91 \\
Repeated games & 3 & 2 & 2 & 1 & 37 & 47.92 & 7.28 \\
Maximin share & 1 & 1 & 1 & 2 & 14 & 13.43 & 11.02 \\
\midrule
Total & 35 & 22 & 21 & 26 & 326 & 225.31 & 67.28 \\
\bottomrule
\end{tabularx}
\end{table}

The register marks 11 questions as answered, including Q2, which a separate
claim settled while its challenge remained a draft. Five other questions
have improved bounds (Q4, Q6, Q7, Q13 and Q18).

\paragraph{Counting runs.}
We counted each published run identifier once across the domain, result
and paper-run records at revision \code{9f8feab}. Each run can include
many model calls. Claude Opus 5.5 accounts for 319 runs. The Modeler,
Setup Reviewer and Prover used about $40\%$ of the weighted tokens.
The function \code{budget.weighted} counts uncached input, output, cache
writes and cache reads with weights of 1, 5, 1.25 and 0.1 respectively.

\subsection{Two searches with different policies}
\label{sec:comparison}

Both policies used revision \code{3e67824}, Claude Opus 5.5 at high effort,
up to two Solvers per round, at most four rounds and a budget of five
million weighted tokens. A step in progress can exceed the budget.
Only the Orchestrator could call the Advisor.

\begin{table}[ht]
\centering
\small
\caption{Each policy ran once per question. Smaller bounds are better.
Stars mark sealed submissions. Other bounds passed the local audit.
Times are in wall-clock hours. \Cref{tab:summary} counts only published runs.}
\label{tab:comparison}
\setlength{\tabcolsep}{4pt}
\begin{tabularx}{\linewidth}{@{}llrrr>{\raggedright\arraybackslash}X@{}}
\toprule
Challenge & Policy & Rounds & Tokens & Time & Bounds proved \\
\midrule
Q7, upper & Fixed & 3 & 5.0M & 1.6\,h & $800/591$, $125413/92769$, $(1072741752/793515661)^{*}$ \\
 & Orchestrator & 1 & 1.9M & 0.5\,h & $680/503$ \\
\addlinespace
Q18, gap & Fixed & 2 & 7.9M & 4.7\,h & $2/47$, $4/95$ \\
 & Orchestrator & 1 & 5.2M & 3.0\,h & $(1/25)^{*}$ \\
\bottomrule
\end{tabularx}
\end{table}

On Q7 both policies began at $2000/1469$. The Orchestrator stopped within
$4\cdot10^{-6}$ of the known lower bound. The fixed policy pursued both
sides and reached \cref{thm:uniform}. On Q18 both began at $1/22$.
The Orchestrator devoted one long attempt to the upper bound and obtained
$1/25$. The fixed policy pursued both sides and reached $4/95$ in a
second round that took it over budget.
\par
\endgroup

\clearpage
\section{The statement of the maximin-share question}
\label{app:statement}

\begin{promptbox}
# The maximin share guarantee for three agents with goods

## Question

What is the largest $r$ such that every instance with three agents with
additive valuations over indivisible goods has an $r$-MMS allocation?

## Definitions

An instance has a finite set $M$ of items and $n$ agents; here $n = 3$.
Agent $i$ has a valuation $v_i$ that gives every item a real value
$v_i(j) \ge 0$, and the value of a set of items is the sum of the values of
its items (additive valuations, goods).

An allocation is a partition of $M$ into $n$ bundles $A_1, \dots, A_n$, one
for each agent; every item is given to exactly one agent, and a bundle may
be empty.

The maximin share of agent $i$ is the largest value that she can secure by
splitting $M$ into $n$ bundles and receiving a bundle of least value:
$\mathrm{MMS}_i = \max \min_{k} v_i(B_k)$, where the maximum is over the
partitions $B_1, \dots, B_n$ of $M$ into $n$ bundles.

For a real $r$, an allocation is $r$-MMS if $v_i(A_i) \ge r \cdot
\mathrm{MMS}_i$ for every agent $i$. The quantity asked for is the largest
$r$ such that every instance with three agents, with any finite number of
items, has an $r$-MMS allocation. A lower bound $\ell$ on it says that every
such instance has an $\ell$-MMS allocation. An upper bound $u$ on it is
shown by one instance that has no $r$-MMS allocation for any $r > u$.

## References

*   U. Feige and A. Norkin, *Improved maximin fair allocation of indivisible
    items to three agents*, arXiv:2205.05363: every instance with three
    agents has an $11/12$-MMS allocation. The same paper shows that the
    worst case is attained with at most 27 items, so the quantity is a
    rational number and the value of a finite program.
*   U. Feige, A. Sapir and L. Tauber, *A tight negative example for MMS fair
    allocations*, WINE 2021, arXiv:2104.04977: an instance with three agents
    and nine items that has no $r$-MMS allocation for $r > 39/40$, and a
    proof that no instance with nine items is worse.

## Answered when

A lower bound above $11/12$, or an upper bound below $39/40$. The exact
value answers it in full.
\end{promptbox}
\end{document}